\documentclass{article}
\usepackage{graphicx}
\usepackage{xcolor}
\usepackage{amsmath,amsfonts,amssymb}
\usepackage[ruled,vlined,linesnumbered]{algorithm2e}
\usepackage{mathtools,amsthm}
\usepackage{tikz}
\usepackage{float}
\usepackage[hidelinks]{hyperref}
\tikzset{every picture/.style={line width=0.75pt}}

\newcommand{\OPT}{\operatorname{OPT}}
\newcommand{\wt}{\operatorname{wt}}

\newcommand{\Nunit}{\mathcal{N}_1}

\newtheorem{theorem}{Theorem}[section]
\newtheorem{lemma}[theorem]{Lemma}
\newtheorem{observation}[theorem]{Observation}

\newtheorem{definition}[theorem]{Definition}
\newtheorem{corollary}[theorem]{Corollary}

\title{Approximating Minimum Spanning Trees of Unit Grid Segments }

\author{
    Arijit Bishnu\thanks{Indian Statistical Institute, Kolkata, India Email address: \href{mailto:arijit@isical.ac.in }{arijit@isical.ac.in }} 
    \and
    Jatin Kumar Dey \thanks{Indian Statistical Institute, Kolkata, India Email address: \href{mailto:jatinkrdey@gmail.com }{jatinkrdey@gmail.com }}
    \and
    Rahul Gangopadhyay\thanks{Department of Computer Science and Engineering, Indian Institute of Technology (ISM), Dhanbad, India. Email address: \href{mailto:rahulgangopadhyay@iitism.ac.in}{rahulgangopadhyay@iitism.ac.in}} 
    \and
    Subhas C. Nandy
    \thanks{Dhirubhai Ambani University, Gandhinagar, Gujarat, India Email address: \href{mailto:subhas_nandy@dau.ac.in}{subhas\_nandy@dau.ac.in}}    
}

\date{}

\begin{document}

\maketitle

\begin{abstract}

We study a natural generalization of the classical Euclidean minimum spanning tree problem on points to line segments, known in the literature as the minimum spanning tree with neighborhoods. We consider pairwise-disjoint, axis-parallel unit segments with integer endpoints. We choose one point per segment and minimize the weight of the Euclidean minimum
spanning tree on the chosen points. The continuous version allows any point on each segment.
The discrete version allows only endpoints of the line segments to be chosen. Deciding whether the minimum
is $n-1$ is NP-complete for both versions. The discrete problem admits
no fully polynomial-time approximation scheme unless $\mathrm{P}=\mathrm{NP}$. We give deterministic efficient
polynomial-time approximation schemes for minimizing this
weight over endpoint selections.
For the continuous version, where choices are not restricted to segment endpoints, our endpoint solution increases the optimal Euclidean MST weight by at most a factor of $\sqrt2$, yielding a $(\sqrt2+\varepsilon)$-approximation. Under the $L_1$ metric, the optimal costs of the two versions are equal.
\end{abstract}

\clearpage

\section{Introduction}\label{sec:introduction}
The classical Minimum Spanning Tree (MST) problem, and its geometric offshoot, the Euclidean minimum spanning tree (EMST) problem have been fundamental problems since Bor{\r{u}}vka's~\cite{boruvka1926minimal,boruvka1926networks} pioneering work a century ago.

A natural generalization arises when the location of each input point
is not fixed but is allowed to vary along a line segment. This motivates the study in this paper -- 
given a set of $n$ pairwise disjoint closed line segments in
the plane, we seek to select exactly one point from each
segment such that the weight of the EMST on the
selected points is minimized. This problem has been studied
in the literature as the EMST  with
neighborhoods problem and in the broader framework of
geometric optimization on imprecise points~\cite{loffler2009data,DeyJalluNandy2018}.

\begin{figure}[H]
\centering
\includegraphics[width=.5\linewidth]{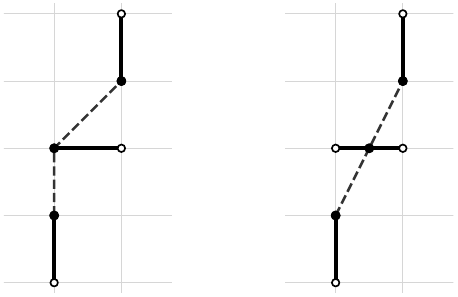}
\caption{EMST-L-D (left) and EMST-L-C (right)}
\label{fig:choices}
\end{figure}

\noindent
\textbf{MST of line segments.}
Let $\mathcal L = \{l_1, \ldots, l_n\}$ be $n$ line segments in the plane, and let $l_i =[a_i, \, b_i]$, where $a_i$ and $b_i$ are the endpoints of each line segment $l_i \in \mathcal L$. For a point set $P$, define
$F(P)=\wt(\operatorname{EMST}(P))$, where $\wt(\cdot)$ denotes the length of the EMST on $P$. Let $P=\{p_1,\ldots,p_n\}$ be a selection of points where each $p_i\in l_i$ for every $i$. The \emph{continuous version} of the MST on line segments can thus be defined as $\OPT_{\mathrm{cont}}=\min_{p_i\in l_i}F(P)$. The \emph{discrete version} of the problem can be defined as $\OPT_{\mathrm{end}}=\min_{p_i\in\{a_i,b_i\}}F(P)$. Unless stated otherwise, $\mathcal L$ is a set of $n$ pairwise-disjoint, axis-parallel unit segments with integer endpoints. Let us term the EMST of line segments problem as EMST-L and the continuous and discrete versions of this problem as EMST-L-C and EMST-L-D, respectively, as shown in Figure~\ref{fig:choices}.
Under the $L_1$ metric, we write $F_1(P)$ for the MST cost on $P$, and denote the optimal costs of the discrete and continuous versions by $\OPT_{\mathrm{end},1}$ and
$\OPT_{\mathrm{cont},1}$, respectively.

\subsection{Our contributions}\label{contriprevwork}\label{sec:overview}
For disjoint unit grid segments, deciding whether the optimum is $n-1$ is NP-complete for both EMST-L-D and EMST-L-C.
EMST-L-D admits no FPTAS unless $\mathrm{P}=\mathrm{NP}$.
For rational $0<\varepsilon\leq1$, we give a deterministic $(1+\varepsilon)$-approximation for EMST-L-D using $2^{O(\varepsilon^{-4})}n\log n$ arithmetic operations.
In $L_2$, we prove $\OPT_{\mathrm{end}}\leq\sqrt{2}\,\OPT_{\mathrm{cont}}$, yielding a deterministic $(\sqrt{2}+\varepsilon)$-approximation for EMST-L-C.
In $L_1$, we prove $\OPT_{\mathrm{end},1}=\OPT_{\mathrm{cont},1}$ and obtain a deterministic EPTAS for both versions with the same running time.

\subsection{Previous work}\label{prevwork}
Our motivation in this paper is twofold. EMST of points is a well-studied topic, and extending it to compute the MST of other geometric objects, like line segments, is worth studying. The other is to compute MST for imprecise points represented as some region, where each point may lie anywhere in its region~\cite{guibas1993constructing,loffler2009data}.
Related work includes convex hulls, minimum enclosing circles, and the traveling
salesman problem with neighborhoods~\cite{lofflerhull,lofflerenclosing,dumit}.

When each representative is chosen from a finite set, that set forms one
cluster of a geometric GMST instance. Myung, Lee, and Tcha~\cite{myung}
proved GMST is NP-hard, and for arbitrary weights it admits no
polynomial-time constant-factor approximation unless $\mathrm{P}=\mathrm{NP}$~\cite{PopThesis}. Given a graph with specified vertices $s$ and $t$, the authors of~\cite{ConsuegraNarasimhanTanigawa2013}
construct $n$ planar sites, each with one or two locations, so that
choosing one location per site yields a minimum EMST of weight $n-1$ if and only if the graph has
a Hamiltonian $s$-$t$ path.

In geometric $k$-MST, any $k$ input points may be chosen~\cite{GargHochbaum1994}.
In group Steiner tree, the tree must meet every group and may use additional
vertices~\cite{GargKonjevodRavi2000}. The authors of~\cite{ChambersEtAl2017}
proved hardness for vertical unit grid segments when minimizing the longest
tree edge, for both endpoint and continuous choices. Mirzanezhad and
Rafiey~\cite{mr} studied a grid model in which tree edges
may join only adjacent cells. Our model allows an edge between any two chosen
endpoints. The authors of~\cite{gong2026minimumspanningtreessquare}
study unit square plots with prescribed entry and exit points.

In \emph{Minimum Spanning Tree with Neighborhoods}, Yang, Lin, Xu, and Xie~\cite{YangEtAl2007} initiated the study
of disjoint disk neighborhoods. For disjoint unit disks, their Theorem~4 gives
a randomized $(1+\varepsilon)$-approximation with success probability at least
$1/2$ and running time $O(n(\log n)^{O(1/\varepsilon)})$ under their
$O(n/\varepsilon)$ bounding-box assumption. We found the patching account
in Yang's thesis~\cite[Lemma~37]{Yang2008} particularly helpful.
Straightening a path removes degree-two bends. If the patch introduces an
auxiliary branch point, one must still remove it within the stated
cost bound while keeping one representative per disk. Transferring this to our endpoint
problem would also need to preserve the two allowed choices per segment.

Fraser~\cite[Chapter~9]{Fraser2012} and the authors of~\cite{DorrigivEtAl2015}
developed this line of work further. For disjoint disks, they
proved that minimizing and maximizing the induced Euclidean MST weight are both
NP-hard and admit no FPTAS unless $\mathrm{P}=\mathrm{NP}$. They gave a
$1/2$-approximation for the maximum. If $k>0$ is the minimum distance between
disks divided by the largest disk radius, their factors are $1+2/k$ for the
minimum and $(k+2)/(k+4)$ for the maximum.

For the $L_1$ metric, Disser, Mihal{\'a}k, Montanari, and
Widmayer~\cite[Theorem~2]{DisserEtAl2014} studied continuous choices
in a graph with prescribed edges. Their construction uses axis-parallel
segments of different lengths and point neighborhoods. Their theorem
states APX-hardness. In their reduction, a satisfiable formula gives
an optimum of at most $t_1$, while an unsatisfiable formula gives an
optimum of at least $t_1+1/4$. Since $t_1$ is polynomially bounded
in the input size, an FPTAS with $\varepsilon<1/(4t_1)$ could
distinguish the two cases in polynomial time. This rules out an FPTAS
unless $\mathrm{P}=\mathrm{NP}$. The ratio of the two bounds is
$1+1/(4t_1)$ and can approach one, so this gap alone does not establish APX-hardness.

\subsection{Roadmap of the Paper}\label{ssec:roadmap}

\begin{figure}[H]
  \centering
  \includegraphics[width=0.8\linewidth]{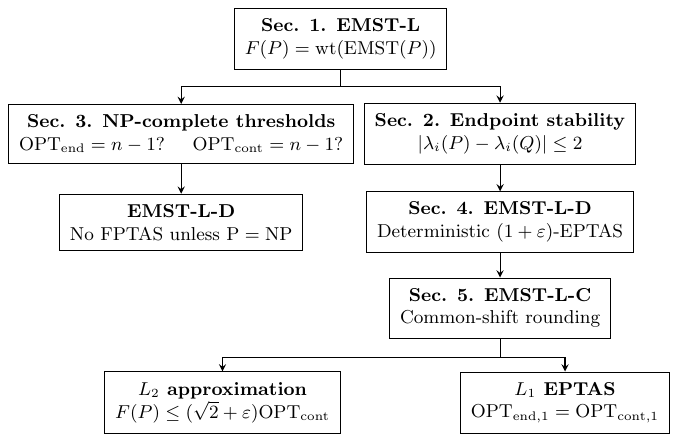}
  \caption{Organization of the paper. Arrows indicate how the results are related.}
  \label{fig:roadmap}
\end{figure}
\section{Structural Properties of Endpoint MSTs}
\label{sec:struct}
Let $P=\{p_1,\ldots,p_n\}$ be an endpoint selection for EMST-L-D,
where $p_i\in\{a_i,b_i\}$ for $l_i=[a_i,b_i]\in\mathcal L$.
Write $\lambda_1(P)\leq\cdots\leq\lambda_{n-1}(P)$ for the edge lengths
of an EMST on $P$ in sorted order. Their sum is $F(P)$.
The next lemma shows that the sequence is the same for every EMST on $P$: the number of edges up to any given weight is determined by the number of connected components at that threshold.

\begin{lemma}\label{lem:1}
Let $G=(V,E)$ be a connected graph with edge weights $w$ and $|V|=n$.
For $t\in\mathbb R$, let $E_{\leq t}=\{e\in E:w(e)\leq t\}$ and
$G_{\leq t}=(V,E_{\leq t})$. For any MST $T$ of $G$, let
$T_{\leq t}=(V,E(T)\cap E_{\leq t})$. Then
$|E(T_{\leq t})|=n-\kappa(G_{\leq t})$, where $\kappa$ counts all
components, including isolated vertices. Thus all MSTs of $G$ have the
same multiset of edge weights.

\end{lemma}

\begin{proof}
We first show that $G_{\le t}$ and $T_{\le t}$ have the same connected components. Since $T_{\le t}$ is a subgraph of $G_{\le t}$, any pair of vertices connected in $T_{\le t}$ is also connected in $G_{\le t}$. 

For the converse, suppose toward a contradiction that some connected component of $G_{\le t}$ splits into two or more connected components in $T_{\le t}$. Then there must exist an edge $uv \in E(G_{\le t})$ whose endpoints $u$ and $v$ lie in different connected components of $T_{\le t}$. Because $uv \in E(G_{\le t})$, its weight satisfies $w(uv) \le t$. Since $T$ is a spanning tree of $G$, there is a unique path between $u$ and $v$ in $T$. Adding the edge $uv$ to $T$ creates a cycle containing this path. Moreover, because $u$ and $v$ are disconnected in $T_{\le t}$, the tree path between them must contain at least one edge $e \notin E(T_{\le t})$, meaning $w(e) > t$. Replacing $e$ with $uv$ yields a spanning tree of strictly smaller total weight than $T$, contradicting the assumption that $T$ is an MST of $G$.

Thus, $T_{\le t}$ and $G_{\le t}$ induce the exact same partition of vertices into connected components, so $\kappa(T_{\le t}) = \kappa(G_{\le t})$. Since $T_{\le t}$ is a forest on $n$ vertices with $\kappa(G_{\le t})$ components, it has $|E(T_{\le t})| = n - \kappa(G_{\le t})$ edges. Because this holds for every threshold $t \in \mathbb{R}$, the sorted list of edge weights is identical across all MSTs of $G$.
\end{proof}
Let $P=\{p_1,\ldots,p_n\}$ and $Q=\{q_1,\ldots,q_n\}$ be two endpoint
selections. For each segment $l_i\in\mathcal L$, let $p_i$ be the
endpoint chosen in $P$ and $q_i$, the endpoint chosen in $Q$. 
\begin{observation}\label{obs:1}\label{eq:pair-stab}
As $p_i$ and $q_i$ are endpoints of $l_i$, their distance is at most one.
Thus, for every $i,j\in\{1,\ldots,n\}$, the triangle inequality gives $\bigl|\|p_i-p_j\|_2-\|q_i-q_j\|_2\bigr|
\le \|p_i-q_i\|_2+\|p_j-q_j\|_2 \le 2.$
\end{observation}

The idea is to transfer the $i$ shortest edges of one EMST to the other selection. These edges still form a forest, and each length changes by at most two.
\begin{lemma}\label{lem:2}
Let $P$ and $Q$ each contain exactly one endpoint from every segment
in $\mathcal L$. For every $i=1,\ldots,n-1$, the $i$-th smallest
edge lengths of the EMSTs on $P$ and $Q$ differ by at most two,
that is, $|\lambda_i(P)-\lambda_i(Q)|\le 2$.

\end{lemma}
\begin{proof}
Fix an index $i \in \{1, \ldots, n-1\}$, and consider the forest $F_i(P)$ formed by the $i$ shortest edges of $\operatorname{EMST}(P)$. This forest has $n - i$ connected components, and its maximum edge weight is $\lambda_i(P)$. 

Now construct a corresponding graph $H_i(Q)$ on the point set $Q$ by connecting $q_r$ and $q_s$ whenever $p_r$ and $p_s$ are connected by an edge in $F_i(P)$. Clearly, $H_i(Q)$ is also a forest with $n - i$ connected components. By Observation~\ref{obs:1}, the weight of every edge in $H_i(Q)$ exceeds the weight of its counterpart in $F_i(P)$ by at most $2$, so every edge in $H_i(Q)$ has weight at most $t = \lambda_i(P) + 2$.

Let $G(Q)$ be the complete Euclidean graph on $Q$. Since $H_i(Q)$ is a subgraph of $G(Q)_{\le t}$, we have $\kappa(G(Q)_{\le t}) \le \kappa(H_i(Q)) = n - i$. Applying Lemma~\ref{lem:1} to $\operatorname{EMST}(Q)$, the number of edges in $\operatorname{EMST}(Q)$ of weight at most $t$ is
\[
n - \kappa(G(Q)_{\le t}) \ge n - (n - i) = i.
\]
Consequently, the $i$-th smallest edge weight of $\operatorname{EMST}(Q)$ satisfies $\lambda_i(Q) \le t = \lambda_i(P) + 2$. By symmetry, swapping the roles of $P$ and $Q$ gives $\lambda_i(P) \le \lambda_i(Q) + 2$, completing the proof.
\end{proof}

\section{NP-completeness}\label{sec:hardness}

Recall that $\mathcal L$ is a family of $n$ $(=|\mathcal L|\geq 1)$ pairwise-disjoint
unit grid segments. For a feasible selection $P$ which contains exactly one
endpoint of each segment of $\mathcal L$, define its unit-distance graph $G_1(P)=(P,E_1(P))$, where $E_1(P)=\{\{u,v\}:u,v\in P,\ u\ne v,\ \|u-v\|_2=1\}.$
\begin{observation}\label{obs:unit}
For every feasible $P$, the weight of an EMST on $P$ satisfies $F(P)\geq n-1$. Equality is achieved if and only
if $G_1(P)$ is connected.
\end{observation}

\begin{definition}[Threshold problem]\label{Threshold Problem}
Given a family $\mathcal L$ of $n$ pairwise-disjoint unit grid segments,
decide whether $\OPT_{\mathrm{end}}(\mathcal L)=n-1$.
\end{definition}

\begin{theorem}\label{thm:npcomplete}
The Threshold problem is NP-complete.
\end{theorem}

\paragraph*{The source problem.}
We give a polynomial-time reduction from Rectilinear Monotone Planar 3-SAT (RMP-3SAT), which is
NP-complete even when a rectilinear drawing is given~\cite{deBergKhosravi2009,deBergKhosravi2012}.
We are given a CNF formula $\varphi$ with $k\geq1$ variables and $m$
clauses, together with its drawing. Each clause has one to three literals
on distinct variables, either all positive or all negative. We ask whether
we can assign truth values to the variables so that every clause is true.

In the drawing, each variable is a horizontal segment on $y=0$. We call
these segments \emph{variable bars}. They are pairwise disjoint. Each
clause also has a horizontal bar. Positive clauses lie above the variable
bars and negative clauses lie below. For each literal, a vertical
\emph{leg} joins its clause bar to its variable bar. Each leg meets only
these two bars, and the legs have disjoint interiors. We call the column
where a leg meets a variable bar a \emph{slot}.

\begin{figure}[tbp]
    \centering
    \includegraphics[width=\linewidth]{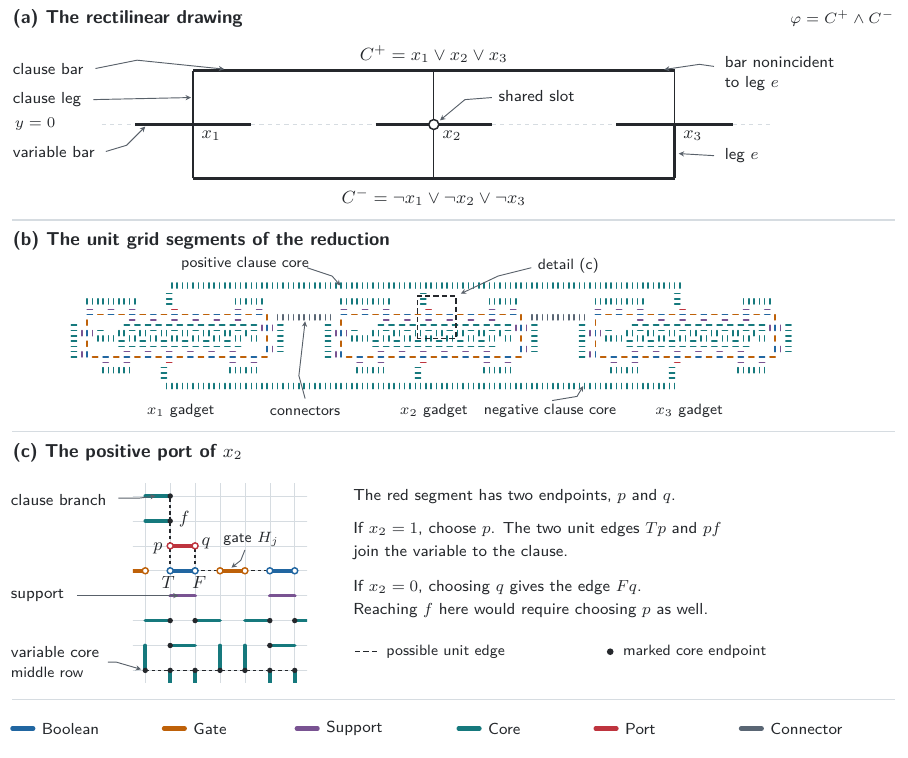}
    \caption{(a) The rectilinear drawing of our running example and (b) the resulting
    unit grid segments. Blue marks Boolean segments, orange gates,
    purple supports, teal cores, red ports, and gray connectors.
    Panel (c) enlarges the positive port of $x_2$ boxed in (b).}
    \label{fig:rmp-schematic}
\end{figure}

Figure~\ref{fig:rmp-schematic}(a) shows the rectilinear drawing of our running example,
\begin{equation}\label{eq:exampleformula}
  C^+=(x_1\vee x_2\vee x_3), \quad C^-=(\neg x_1\vee\neg x_2\vee\neg x_3), \quad \varphi=C^+\wedge C^-.  
\end{equation}
 
In the same figure, two legs meet $x_3$ at the same
point. We call the lower leg $e$ and the upper leg $e'$. The leg $e$
joins $x_3$ to the clause bar $C^-$, and $e'$ joins $x_3$ to the clause
bar $C^+$. We say that $C^+$ is \emph{nonincident} to $e$ because $e$
does not touch $C^+$.

\paragraph*{Overview of the reduction.}
By Observation~\ref{obs:unit}, deciding whether $\OPT_{\mathrm{end}}(\mathcal{L}) = n - 1$ reduces to deciding whether $G_1(P)$ is connected for some feasible endpoint selection $P$. We prove this is NP-hard via a reduction from Rectilinear Monotone Planar 3-SAT (RMP-3SAT).

In the rectilinear drawing of a given RMP-3SAT formula $\varphi$, variables are represented as pairwise-disjoint horizontal bars along $y = 0$, and clauses are represented as horizontal bars above or below them, joined by vertical legs. Simply subdividing each original line segment into collinear unit segments is insufficient, as we must enforce logical consistency and prevent unintended connections. Instead, we construct our unit-segment instance $\mathcal{L}(\varphi)$ as follows:
\begin{itemize}
    \item \textbf{Variable gadgets:} We expand each variable bar into a flat rectangular arrangement of unit grid segments. This two-dimensional widening provides the internal space needed to enforce a consistent truth assignment (either all $1$ or all $0$) around the boundary of the variable gadget while maintaining internal connectivity.
    \item \textbf{Connectors:} To link consecutive variable gadgets together, we place a horizontal array of vertical unit segments spaced one unit apart in the gaps between adjacent rectangles. These connectors allow all variable gadgets to form a single connected component regardless of their assigned truth values.
    \item \textbf{Clause gadgets (legs and bars):} Each clause leg is widened and realized as a vertical column of horizontal unit segments spaced one unit apart, ensuring that one endpoint from each segment aligns along a single vertical path. Similarly, each clause bar is replaced by a horizontal row of vertical unit segments spaced one unit apart. At the interface between a variable gadget and a clause leg, a literal port regulates connectivity: a unit path through the port joins the clause leg to the chosen Boolean endpoint only when the corresponding literal evaluates to true.
\end{itemize}

By construction, all variable gadgets can be connected to one another via the connectors irrespective of the truth assignment, while distinct clause gadgets are sufficiently separated so that they cannot connect directly to one another. Therefore, the only way a clause core can connect to a variable gadget is through a port corresponding to a satisfied literal. We will show that $G_1(P)$ is connected for some endpoint selection $P$ of the $n$ segments in $\mathcal L(\varphi)$ if and only if $\varphi$ admits a satisfying truth assignment, giving
\begin{equation}\label{eq:reduction}
\begin{aligned}
 \varphi\text{ is satisfiable}
 &\iff G_1(P)\text{ is connected for some feasible selection }P
       \text{ of }\mathcal L(\varphi)\\
 &\iff \OPT_{\mathrm{end}}(\mathcal L(\varphi))=n-1.
\end{aligned}
\end{equation}

\subsection{The drawing and the positions}\label{subs:31}

We number the variables from left to right, as in Figure~\ref{fig:rmp-schematic}(a).
A grid column has constant $x$, and a grid row has constant $y$.

If a leg meets the end of a variable bar, we extend the bar slightly
into the gap beside it. The leg stays in place and now meets the interior
of the bar. For each clause we keep the part of its bar between its
outermost legs. For a one-literal clause this is just one point.

We number the $q_i$ slots of $x_i$ from left to right, starting at one. Each slot has
at least one leg, so if $x_i$ occurs $d_i$ times, then
\begin{equation}\label{eq:slots}
 q_i\leq d_i,\qquad Q:=\sum_i q_i\leq\sum_i d_i\leq3m.
\end{equation}
We rank the clause heights separately above and below $y=0$, starting
with rank zero at the height closest to the variables. Let $h_C$ be
the rank of clause $C$. We keep the order of heights and slots from the
drawing. To leave room for the legs, we put consecutive slots of each
variable $B=16$ units apart. Let $L_i$ and $R_i$ be the left and right
sides of the rectangle for $x_i$, and let $W_i$ be its width. We use
$[L_i,R_i]\times[0,8]$ with
\begin{equation}\label{eq:placement}
 L_i=B\left(2(i-1)+\sum_{t<i}q_t\right),\qquad
 W_i=B(q_i+1)+2,\qquad R_i=L_i+W_i.
\end{equation}
At slot $j$, an upper leg meets the top edge at $(c^+_{i,j},8)$ and a lower
leg meets the bottom edge at $(c^-_{i,j},0)$. The lower leg lies one column
to the left of the upper leg when both use the same slot.
\begin{equation}\label{eq:columns}
 c^+_{i,j}=L_i+Bj,\qquad c^-_{i,j}=L_i+Bj-1.
\end{equation}
We place clause $C$ at height
\begin{equation}\label{eq:heights}
 Y_C=13+Bh_C \quad\text{for a positive clause},\qquad
 Y_C=-5-Bh_C \quad\text{for a negative clause}.
\end{equation}

\begin{figure}[htbp]
  \centering
  \includegraphics[width=\linewidth]{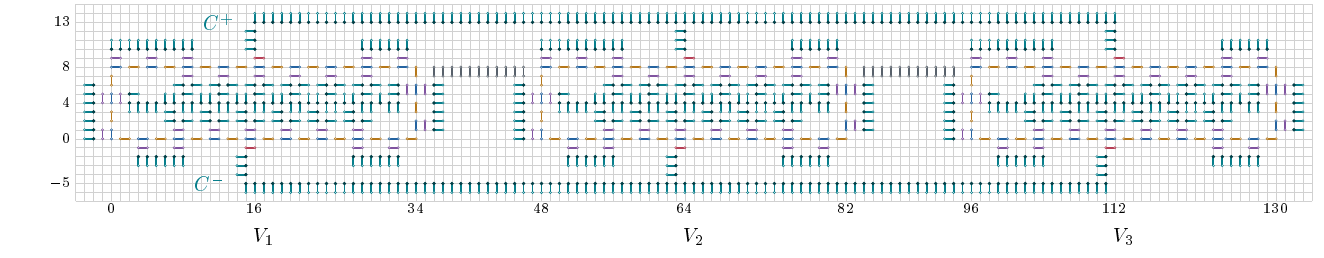}
  \caption{The running example $\varphi=C^+\land C^-$ on the gray unit grid, showing the three variable gadgets $\mathcal{V}_1,\mathcal{V}_2,\mathcal{V}_3$ and the two clause gadgets $C^+$ and $C^-$. Filled teal dots show the marked endpoints.}
  \label{fig:complete-instance-grid}
\end{figure}

For each core segment, its \emph{marked endpoint} is the one we list first (Figure~\ref{fig:complete-instance-grid}).

\subsection{Variable gadget}\label{subs:32}

\begin{figure}[tbp]
\centering
\includegraphics[width=.58\linewidth]{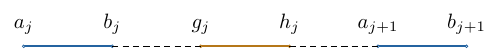}
\caption{Blue segments carry the Boolean state. The orange gate rules out a
$1$ followed by a $0$ (choosing $a_j$ and $b_{j+1}$). Dashed lines are the two possible unit links to the gate.}\label{fig:gate}
\end{figure}

We first describe the variable gadget in local coordinates for $x_i$ with its left side at $x=0$ and
width $W=W_i$, then move it right by $L_i$. From the top left corner $(0,8)$, we follow the top edge to the right,
turn down toward the bottom right corner, and continue clockwise, numbering
the $\lambda=2(W+8)$ boundary lattice points $v_0,\ldots,v_{\lambda-1}$. Since $W\equiv2\pmod4$, we can
take the points four at a time. The first two give a \emph{Boolean segment}
and the next two give a \emph{gate} (Figure~\ref{fig:gate}).
\begin{equation}\label{eq:cycle}
 B_j=[a_j,b_j]=[v_{4j},v_{4j+1}],\qquad
 H_j=[g_j,h_j]=[v_{4j+2},v_{4j+3}].
\end{equation}
The index $j$ runs from $0$ to $\lambda/4-1$, and the last gate is followed cyclically by the first Boolean segment. We choose $a_j$ for state $1$ (true) and
$b_j$ for state $0$ (false). If a $1$ is followed by a $0$, whichever endpoint
we choose on the gate between them has no chosen unit neighbor. Since the boundary is cyclic, any mixture of the two states contains such a transition.

\begin{figure}[tbp]
\centering
\includegraphics[width=.74\linewidth]{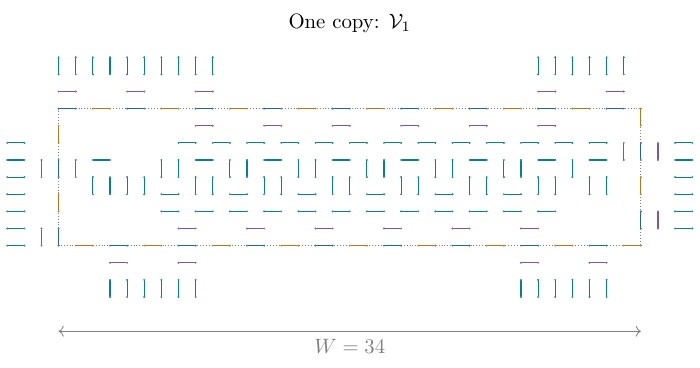}
\caption{Variable gadget $\mathcal{V}_1$ for $x_1$ ($W=34$). The central rail runs along $y=4$, and purple supports join the chosen Boolean endpoints on the boundary to the teal core.}
\label{fig:examplevariable}
\end{figure}

The teal segments form the \emph{variable core}. If all Boolean segments
have the same state, the purple supports join their chosen endpoints to
the core (Figure~\ref{fig:examplevariable}).

\paragraph*{Interior.}
Along the middle row of the rectangle, the marked endpoints $(t,4)$ for $2\leq t\leq W-2$
form a horizontal unit path called the \emph{rail}. Consider an interior support just below the top edge, from $(u,7)$ to
$(u+1,7)$. Its left endpoint reaches $(u,6)$ directly, and its right
endpoint reaches $(u,6)$ through $(u+1,6)$.
From $(u,6)$ the path goes straight down through $(u,5)$ to $(u,4)$.

\paragraph*{Exterior.}\label{eq:envelope}
Near the corners these paths run just outside the rectangle. We give their coordinates
in the \hyperref[app:proof-lem:geometry]{proof of Lemma~\ref*{lem:geometry}}. The whole gadget fits in
$[L_i-3,R_i+3]\times[-3,11]$.

\subsection{Literal gadget}\label{subs:33}

\begin{figure}[tbp]
\centering
\includegraphics[width=.69\linewidth]{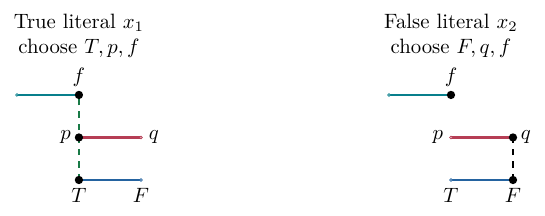}
\caption{Chosen endpoints at a positive port for a true literal (left: the path $T,p,f$) and a false literal (right: the edge $Fq$ leaves $f$ disconnected from the variable at this port).}
\label{fig:port}\label{fig:examplechoices}
\end{figure}

For each literal we place a horizontal unit segment $[p,q]$, called its
\emph{port}, one unit above or below the variable rectangle
(Figure~\ref{fig:rmp-schematic}(c)). Write $c$ for the $x$-coordinate of
the leg at slot $j$ of $x_i$, using $c^+_{i,j}$ above the rectangle
and $c^-_{i,j}$ below it. The left endpoint $p$ lies on the leg and $q$ is one unit to its right.
\begin{equation}\label{eq:port}
 [p,q]=[(c,y),(c+1,y)],\qquad
 y=9\text{ for a positive literal},\quad
 y=-1\text{ for a negative literal}.
\end{equation}
On the Boolean segment beside the port, let \(T\) be the Boolean endpoint at unit distance from \(p\), and let \(F\) be the Boolean endpoint at unit distance from \(q\). Along the top edge we count from
left to right and $c-L_i\equiv0\pmod4$, so $T$ is the state-$1$ endpoint. Along the bottom edge
we count from right to left and $c-L_i\equiv3\pmod4$, so $T$ is the state-$0$ endpoint.
Thus we choose $T$ when the literal is true and $F$ when it is false.
The nearest marked endpoint of the clause branch, denoted by $f$, lies directly
above $p$ at $(c,10)$ for a positive literal and directly below $p$ at
$(c,-2)$ for a negative one. At a true literal, choosing $p$ and $f$ gives the unit path $T,p,f$.
At a false literal, choosing $q$ attaches the port to $F$
(Figure~\ref{fig:port}).

\subsection{Joining the variable gadgets}\label{subs:34}

\begin{figure}[tbp]
\centering
\includegraphics[width=\linewidth]{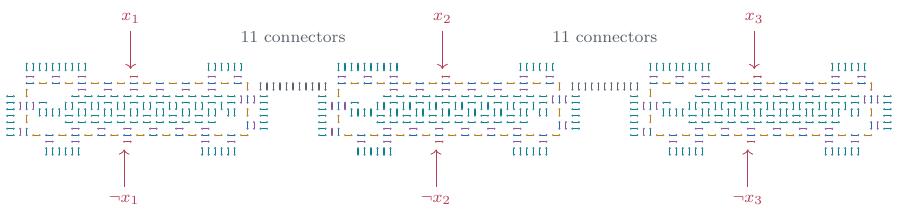}
\caption{Gray connectors join neighboring variable gadgets near their top edges, independently of the chosen truth states.}
\label{fig:exampleports}
\end{figure}

Between consecutive rectangles we place the vertical unit segments
\begin{equation}\label{eq:connectors}
 [(t,7),(t,8)],\qquad R_i+2\leq t\leq L_{i+1}-2,\quad t\in\mathbb Z.
\end{equation}
We choose the lower endpoint $(t,7)$ in each column. Consecutive choices
are one unit apart, so they form a path. Its two ends are one unit above
the marked endpoints $(R_i+2,6)$ and $(L_{i+1}-2,6)$, one in each variable
gadget. Thus, the path connects the two variable gadgets regardless of their truth values. Each gap is $14$ units wide and uses $11$ segments (Figure~\ref{fig:exampleports}).

\subsection{Clause gadget}\label{subs:35}

For a clause $C$ with $r_C$ literals, read its legs from left to right and
write their $x$-coordinates as $c_1<\cdots<c_{r_C}$. Fix one such coordinate
$c$. Starting at $f$, follow the leg toward the bar at height
$Y=Y_C$. At each integer height $y$ before the bar, place a horizontal
unit segment with marked endpoint $(c,y)$ on the leg and its other
endpoint one step left.
\begin{equation}\label{eq:upperlegs}
 [(c,y),(c-1,y)],\qquad
 \begin{cases}
 10\leq y<Y,&C\text{ positive},\\
 Y<y\leq-2,&C\text{ negative}.
 \end{cases}
\end{equation}
Along the bar, from the leftmost leg to the rightmost, we place the vertical segments
\begin{equation}\label{eq:upperbar}
 [(t,Y),(t,Y+\sigma)],\qquad c_1\leq t\leq c_{r_C},
\end{equation}
where $t$ is an integer, $\sigma=1$ above the variables and $\sigma=-1$
below them. Their marked endpoints $(t,Y)$ all lie on the bar. We call the branches and bar together the \emph{clause core}
$\mathcal K_C$. If we choose their marked endpoints, consecutive points
on each branch are one unit apart, as are consecutive points on the bar.
Thus one true literal can connect the entire clause core to a variable.

\subsection{Correctness}\label{subs:36}

To ensure that no unintended unit edge bypasses a gate or a port, we first check which unit edges are possible.
Let $\mathcal E$ be the set of all input endpoints. For $v\in\mathcal E$,
we write $\Nunit(v)=\{w\in\mathcal E:\|v-w\|_2=1\}$.

\begin{lemma}\label{lem:geometry}
All input segments are pairwise disjoint. The unit neighbors of
each gate and port are
\begin{align}
 \Nunit(g_j)&=\{h_j,b_j\},&
 \Nunit(h_j)&=\{g_j,a_{j+1}\},\label{eq:gateneighbors}\\
 \Nunit(p)&=\{q,T,f\},&
 \Nunit(q)&=\{p,F\}.\label{eq:portneighbors}
\end{align}
Every unit edge from a clause core to a point outside it joins
the first branch point $f$ to $p$ at one of its own ports.
\end{lemma}

\subsection*{Proof of Lemma~\ref{lem:geometry}}
\phantomsection\label{app:proof-lem:geometry}

\paragraph*{Coordinates of the variable supports and cores.}
We use local coordinates for the variable gadget in
Figure~\ref{fig:examplevariable}, taking the rectangle to be
$[0,W]\times[0,8]$, where $W=W_i$. To place the gadget
for $x_i$, we add $L_i$ to each $x$-coordinate.
For every core segment listed below, the first endpoint
is its marked point. All coordinate ranges are over integers.

\noindent\emph{Interior.}
Along the top edge, for each $u=8,12,\ldots,W-6$,
we place a support
\[
 [(u,7),(u+1,7)]
\]
and three core segments
\[
 [(u,6),(u-1,6)],\quad
 [(u+1,6),(u+2,6)],\quad
 [(u,5),(u+1,5)].
\]
Similarly, along the bottom edge, for each
$u=7,11,\ldots,W-7$, we place a support
\[
 [(u,1),(u+1,1)]
\]
and three core segments
\[
 [(u,2),(u-1,2)],\quad
 [(u+1,2),(u+2,2)],\quad
 [(u,3),(u-1,3)].
\]

The middle row consists of vertical core segments
$[(t,4),(t,\eta_t)]$ for $2\leq t\leq W-2$, where
\begin{equation}\label{eq:rail}
 \eta_t=
 \begin{cases}
  3,&t\equiv0,1\pmod4
       \text{ or }t\in\{2,3,W-3\},\\
  5,&\text{otherwise}.
 \end{cases}
\end{equation}
Their marked points $(t,4)$ form the rail.

Near the left edge, we place the support
$[(1,4),(1,5)]$ and the core segment
$[(2,5),(3,5)]$.
Near the right edge, we place the support
$[(W-1,5),(W-1,6)]$ and the core segments
$[(W-2,y),(W-3,y)]$ for $y=5,6$.

\noindent\emph{Exterior.}
Outside the left edge, we place the core segments
\[
 [(-2,y),(-3,y)],\qquad 0\leq y\leq6,
\]
and the supports $[(-1,y),(-1,y+1)]$ for $y=0,4$.
Outside the right edge, we place the core segments
\[
 [(W+2,y),(W+3,y)],\qquad 1\leq y\leq6,
\]
and the supports $[(W+1,y),(W+1,y+1)]$ for $y=1,5$.

Above the two ends of the top edge, we place core segments
$[(t,10),(t,11)]$ for
\[
 0\leq t\leq9
 \qquad\text{or}\qquad
 W-6\leq t\leq W-1,
\]
and supports $[(u,9),(u+1,9)]$ for
$u\in\{0,4,8,W-6,W-2\}$.

Below the two ends of the bottom edge, we place core
segments $[(t,-2),(t,-3)]$ for
\[
 3\leq t\leq8
 \qquad\text{or}\qquad
 W-7\leq t\leq W-2,
\]
and supports $[(u,-1),(u+1,-1)]$ for
$u\in\{3,7,W-7,W-3\}$.

\begin{proof}
\emph{Disjointness of the segments.}
Since all input segments are unit grid segments, two
segments can intersect only if they share an endpoint.
We therefore check that all their endpoints are distinct.

On the boundary of a variable rectangle, each lattice
point belongs to exactly one Boolean segment or gate
by~\eqref{eq:cycle}. Inside the rectangle, consecutive
groups in rows $2$ and $6$ occupy disjoint sets of four
consecutive columns. In row $5$, the upper groups use
columns congruent to $0$ or $1$ modulo four, while in
row $3$, the lower groups use columns congruent to
$2$ or $3$ modulo four. The choice of $\eta_t$
in~\eqref{eq:rail} avoids these occupied columns.
The exceptional columns $2,3,W-3$ lie outside the lower
groups in row $3$, and choosing $\eta_t=3$ at these
columns leaves room for the side cores in row $5$.
Thus, the interior segments have distinct endpoints.

The exterior segments lie strictly outside the rectangle.
The groups at opposite ends of the top and bottom edges
are separated by at least $W-15\geq3$ units, since
$W\geq18$. The coordinate ranges also separate these
groups from the exterior segments along the vertical sides.

By~\eqref{eq:placement}, consecutive variable rectangles
are $14$ units apart. Since each gadget extends at most
three units beyond either vertical side, their bounding
boxes are eight units apart. The connectors occupy rows
$7$ and $8$, above the exterior side cores, and their
columns are at least two units away from either rectangle.
Thus, the connectors do not share endpoints with the
variable gadgets.

By~\eqref{eq:columns}, the local columns of the upper
ports range from $16$ to $W-18$, and those of the lower
ports range from $15$ to $W-19$. These columns leave
sufficient space between the ports, their clause branches,
and the exterior corner groups.
By~\eqref{eq:heights}, the clause bars lie at least two
rows beyond the bounding boxes of the variable gadgets.

Consider a leg and a nonincident clause bar on the
same side of the variable rectangles. By planarity of
the given rectilinear drawing, either the leg lies
outside the horizontal span of the bar or it ends
before reaching the height of the bar.
Equations~\eqref{eq:columns} and~\eqref{eq:heights}
preserve these relative positions. Distinct leg columns
and distinct clause heights on the same side are
separated by at least $B=16$ units.
Clause bars at the same height occupy disjoint intervals.
Even after allowing one unit for the endpoints of the
segments on either side, the separation between a leg
and a nonincident bar is at least $14$ units in one
coordinate.

Within a clause core, distinct branches occupy distinct
columns separated by at least $16$ units. Each branch
ends one row before its clause bar, and the bar segments
extend away from the branches. Hence, the clause core
segments have distinct endpoints.

Together, these observations establish that all input
segments are pairwise disjoint.

\emph{Unit neighbors of gates.}
Recall that $\Nunit(v)$ denotes the set of all input
endpoints at unit distance from $v$. Since the endpoints
have integer coordinates, we need only examine the four
lattice neighbors of each endpoint.

By~\eqref{eq:cycle}, the neighbors of $g_j$ and $h_j$
along the rectangle boundary are precisely those in
the sets $\{h_j,b_j\}$ and $\{g_j,a_{j+1}\}$,
respectively. We show that neither endpoint has a unit
neighbor outside the boundary.

Along the top edge, the gate endpoints lie in columns
congruent to $2$ or $3$ modulo four, while the supports
and ports adjacent to this edge lie in columns congruent
to $0$ or $1$ modulo four. Along the bottom edge, the
corresponding residues are $1,2$ for gates and $3,0$
for supports and ports.

On the left edge, the gate endpoints lie at heights
$2,3,6,7$, while the adjacent supports occupy heights
$0,1,4,5$. On the right edge, the noncorner gate endpoints
lie at heights $3,4,7$, while the adjacent supports occupy
heights $1,2,5,6$.

The two right corners belong to gates, and their outward
lattice neighbors
\[
 (W+1,8),\quad (W,9),\quad
 (W+1,0),\quad (W,-1)
\]
are empty. The two left corners belong to Boolean segments.

The core segments and connectors introduce no additional
unit neighbors of gate endpoints. This accounts for all
gate endpoints and proves~\eqref{eq:gateneighbors}:
\[
 \Nunit(g_j)=\{h_j,b_j\},
 \qquad
 \Nunit(h_j)=\{g_j,a_{j+1}\}.
\]

\emph{Unit neighbors of ports.}
Consider a port $[p,q]$ and recall that $T$ and $F$
are the adjacent Boolean endpoints corresponding to the
literal being true and false, respectively.
The first marked point of the corresponding clause
branch is $f$.

By~\eqref{eq:port}, the points $T,p,f$ lie in the same
column at consecutive heights, read upwards for a
positive literal and downwards for a negative literal
(Figure~\ref{fig:port}). The horizontal neighbors of
$p$ are $q$ and an empty lattice point. Thus,
$\Nunit(p)=\{q,T,f\}$.

The Boolean endpoint $F$ lies one unit from $q$ toward
the variable rectangle. Since the branch segment at $f$
extends to the left, away from $q$, the lattice neighbor
of $q$ toward the clause branch is empty. Its horizontal
neighbor other than $p$ is also empty.
Hence, $\Nunit(q)=\{p,F\}$.
This proves~\eqref{eq:portneighbors}.

Finally, the separation between clause cores and other
gadgets established above rules out any additional unit
edges leaving a clause core. Near a port, the only such
edge is $fp$, joining the first marked point of the
branch to its own port.
\end{proof}

We next verify that each variable gadget can be connected internally in either truth state.

\begin{lemma}\label{lem:states}
For either state $z$, we can choose one endpoint per segment in the variable gadget
so that the unit graph is connected, every marked endpoint of the core is chosen and every
Boolean segment has state $z$.
\end{lemma}

\begin{proof}
We first choose the endpoints of the Boolean segments
and gates according to the required state.
In state $1$, we choose $a_j$ and $h_j$ for every $j$.
By~\eqref{eq:gateneighbors}, $h_j$ is adjacent to the
chosen endpoint $a_{j+1}$ of the next Boolean segment.
In state $0$, we choose $b_j$ and $g_j$, so $g_j$ is
adjacent to $b_j$.

In either state, we choose every marked core point and
the endpoint of each support adjacent to the chosen
Boolean endpoint. We show that every chosen point has
a unit path to the rail along $y=4$.

\emph{Interior supports and cores.}
Consider an upper support $[(u,7),(u+1,7)]$.
If we choose $(u,7)$, it is adjacent to the marked
point $(u,6)$. If we choose $(u+1,7)$, it is adjacent
to $(u+1,6)$, which in turn is adjacent to $(u,6)$.
In either case, the marked points
\[
 (u,6),\ (u,5),\ (u,4)
\]
give a unit path to the rail.
Similarly, each lower support connects to the rail
through the marked points
\[
 (u,2),\ (u,3),\ (u,4),
\]
using $(u+1,2)$ when necessary.

The interior support along the left edge connects to
$(2,4)$ either directly or through $(2,5)$.
The interior support along the right edge connects to
$(W-2,4)$ through the marked points in rows $5$ and $6$.
Thus, all chosen endpoints of the interior supports
and cores are connected to the rail.

\emph{Exterior supports and cores.}
The marked points in each exterior core form a horizontal
or vertical unit path. Each exterior support connects
its chosen Boolean endpoint to this path.

Along the top edge, the Boolean segments occupy columns
$u,u+1$ for $u=0,4,\ldots,W-2$. The interior groups
serve those with $u=8,12,\ldots,W-6$, while the exterior
groups serve the Boolean segments near the two ends.
The interior and exterior supports meet the same Boolean
segments at $u=8$ on the left and $u=W-6$ on the right.
Therefore, in either state, the two exterior core paths
connect through these Boolean segments to the interior
cores and hence to the rail.

Along the bottom edge, the Boolean segments occupy
columns $u,u+1$ for $u=3,7,\ldots,W-3$.
The same argument applies, with the interior and exterior
supports sharing Boolean segments at $u=7$ and $u=W-7$.

Along the left edge, the interior and exterior supports
meet the same chosen Boolean endpoint at height $4$ or
$5$. Along the right edge, they meet the same chosen
Boolean endpoint at height $5$ or $6$.
These shared Boolean endpoints connect the exterior
side cores to the interior cores.

Thus, every chosen Boolean endpoint, support endpoint
and marked core point has a unit path to the rail.
Every chosen gate endpoint is adjacent to a chosen
Boolean endpoint. Since the marked points of the rail
form a connected unit path, the unit-distance graph
of the entire variable gadget is connected in either
state.
\end{proof}

\begin{lemma}\label{lem:assignment}
If $G_1(P)$ is connected, all Boolean segments of each variable
have the same state.
\end{lemma}
\begin{proof}
Suppose both states occur on one rectangle. As we go once around its
boundary, some state $1$ must be followed by state $0$. At the gate between these two Boolean segments, we
have chosen $a_j$ and $b_{j+1}$, leaving both $b_j$ and $a_{j+1}$
unchosen. By~\eqref{eq:gateneighbors}, neither gate endpoint then has a
chosen neighbor outside the gate. We can choose only one endpoint of the
gate itself, so that point is isolated. This contradicts connectivity.
\end{proof}

\begin{figure}[tbp]
\centering
\includegraphics[width=\linewidth]{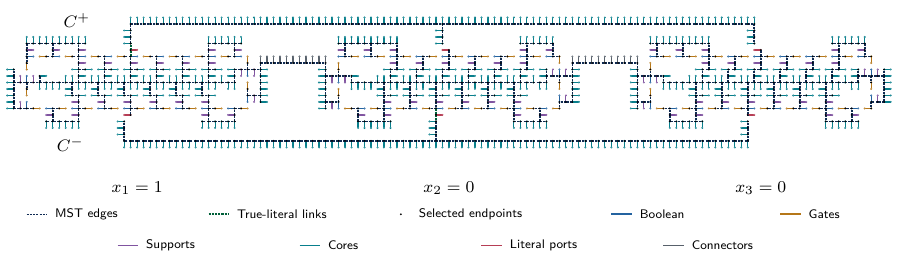}
\caption{For the satisfying assignment $(x_1,x_2,x_3)=(1,0,0)$, black dots mark $780$ selected endpoints. Dark blue shows a tree of $779$ unit edges, green the true-literal links, and lighter colors the input segments.}
\label{fig:exampleselection}
\end{figure}

\begin{lemma}\label{lem:equivalence}
The formula $\varphi$ is satisfiable if and only if there is an endpoint
selection $P$ for which $G_1(P)$ is connected.
\end{lemma}
\begin{proof}
Suppose first that $\varphi$ has a satisfying assignment. For each variable,
we use Lemma~\ref{lem:states} to choose endpoints in its assigned state.
The lower endpoints of the connectors join the variable gadgets from left to right.
In each clause core we choose all marked endpoints. At a true
literal we choose $p$, so the unit path $f,p,T$ joins the clause to its variable gadget. At a false literal we choose $q$, which joins the variable at $F$.
Every clause has a true literal. Thus every clause core and every port
is connected to the variable gadgets, and $G_1(P)$ is connected (Figure~\ref{fig:exampleselection}).

Conversely, suppose $G_1(P)$ is connected. By Lemma~\ref{lem:assignment},
the choices on each rectangle give one truth value for its variable.
Consider any clause. Since $G_1(P)$ is connected, there is a simple path
from a chosen endpoint of its core to a variable gadget.
By Lemma~\ref{lem:geometry}, the first edge leaving the core is $fp$ at
one of its ports. The path has already used $f$, and choosing $p$ rules
out $q$ on the same segment. By~\eqref{eq:portneighbors}, the only way
forward is through $T$. Thus $T$ is chosen and this literal is true.
This holds for every clause, so the assignment satisfies $\varphi$.
\end{proof}

\subsection*{Size of the construction}\label{subs:37}

We first count the segments in a variable gadget of
width $W$. Its rectangle has $2(W+8)$ boundary lattice
points, each belonging to exactly one Boolean segment
or gate. Thus, the boundary contributes $W+8$ segments.

Along each of the top and bottom edges, there are
$(W-10)/4$ interior groups, each consisting of one
support and three core segments. Together, these
groups contribute $2(W-10)$ segments.
The rail contributes $W-3$ segments, and the two
interior side groups contribute five segments.
The exterior groups along the vertical sides contribute
$17$ segments, while those above and below the rectangle
contribute $37$ segments.

Hence, for the variable gadget $\mathcal V_i$, we obtain
\begin{equation}\label{eq:variablecount}
\begin{aligned}
 |\mathcal V_i|
 &= (W_i+8)+2(W_i-10)+(W_i-3)+5+17+37\\
 &=4W_i+44\\
 &=64q_i+116,
\end{aligned}
\end{equation}
where the last equality follows from~\eqref{eq:placement}
with $B=16$.

Consider a clause $C$ with $r_C$ literals and leg
columns $c_1<\cdots<c_{r_C}$. Let
$\delta_C=(c_{r_C}-c_1)/B$, which is an integer
by~\eqref{eq:columns}.

By~\eqref{eq:heights} and~\eqref{eq:upperlegs},
each branch contains $3+Bh_C$ segments and has one
port. The clause bar contains $B\delta_C+1$ segments
by~\eqref{eq:upperbar}. Thus, the total number of
segments associated with clause $C$, including its
ports, is
\begin{equation}\label{eq:clausecount}
 M_C=r_C(4+Bh_C)+B\delta_C+1.
\end{equation}

There are $11$ connector segments between each pair
of consecutive variable gadgets.
Summing over the $k$ variable gadgets, the $k-1$
gaps between them, and all clauses, we obtain
\begin{equation}\label{eq:totalcount}
\begin{aligned}
 n
 &=\sum_{i=1}^{k}|\mathcal V_i|
   +11(k-1)+\sum_C M_C\\
 &=64Q+127k-11+\sum_C M_C,
\end{aligned}
\end{equation}
where $Q=\sum_{i=1}^{k}q_i$.

In our running example, each variable has one slot,
so each variable gadget contains $180$ segments.
There are two gaps, each containing $11$ connectors,
and two clauses, each contributing $109$ segments.
Hence,
\[
 n=3\cdot180+2\cdot11+2\cdot109=780.
\]

It remains to bound the size of the construction in
terms of $k$ and $m$. By~\eqref{eq:slots},
\[
 Q\leq3m,
 \qquad
 \sum_C r_C\leq3m.
\]
By~\eqref{eq:columns}, the slot indices on either side
of the variable rectangles range from $1$ to
$2(k-1)+Q$. Therefore,
\[
 \delta_C\leq2k+3m-1.
\]
Since clause heights are ranked separately on the two
sides, the $j$-th clause in height order on either side
has rank at most $j-1$. Using $r_C\leq3$, we obtain
\[
 \sum_C r_Ch_C\leq\frac{3m(m-1)}{2}.
\]
Substituting these bounds
into~\eqref{eq:clausecount} and~\eqref{eq:totalcount},
with $B=16$, gives
\begin{equation}\label{eq:polysize}
 n\leq72m^2+32km+165m+127k-11.
\end{equation}
Moreover, all coordinates are integers of magnitude
$O(k+m)$ by~\eqref{eq:placement}--\eqref{eq:heights}.
Thus, the construction has polynomial size and can
be carried out in polynomial time.

\begin{proof}[Proof of Theorem~\ref{thm:npcomplete}]
By~\eqref{eq:slots}--\eqref{eq:heights}, the construction lies in an integer
box of side $O(k+m)$, and its segment endpoints are all distinct, so it
contains only $O((k+m)^2)$ segments. We construct them in polynomial time by sorting the slots
and heights and listing the segments. Lemma~\ref{lem:equivalence} and
Observation~\ref{obs:unit} give~\eqref{eq:reduction}. To check a certificate,
we read one endpoint per segment, identify the four possible lattice neighbors of each chosen
point, and test $G_1(P)$ for connectivity. This also proves membership in NP.
\end{proof}

\begin{corollary}\label{cor:no-fptas}
EMST-L-D is NP-hard and admits no FPTAS unless
$\mathrm P=\mathrm{NP}$.
\end{corollary}
\begin{proof}
An optimal endpoint selection decides the threshold problem by Observation~\ref{obs:unit}.
Any lattice edge longer than one has length at least $\sqrt2$, so a tree containing
such an edge costs at least $n-2+\sqrt2$. Suppose we had an FPTAS and ran it with
$\varepsilon=1/(4n)$. On a yes-instance its answer would cost at most
$(1+\varepsilon)(n-1)<n-2+\sqrt2$, so its unit graph would be connected.
On a no-instance every selection fails this test. Since $1/\varepsilon=4n$,
we could decide the threshold problem in polynomial time.
\end{proof}

\begin{corollary}\label{cor:continuous-threshold}
For EMST-L-C, deciding whether $\OPT_{\mathrm{cont}}=n-1$ is NP-complete on disjoint
unit grid segments.
\end{corollary}

If a continuous selection has a spanning tree of cost $n-1$, every edge
of that tree is a horizontal or vertical unit edge. Rounding both coordinates of every point
down therefore preserves these edges and gives an endpoint selection.
\begin{proof}
Each unit grid segment is the product of its projections onto the two axes.
If two segments are disjoint, their projections are therefore disjoint on
at least one axis. On that axis the gap is at least one, since the projection
endpoints are integers. Two chosen points can be at distance one only if
they differ by one on this axis and agree on the other.

An optimal continuous selection exists: for each of the finitely many trees
on the labels, the tree length is continuous on the product of the closed
segments, which is compact. Every tree has $n-1$ edges of length at least
one. At cost $n-1$ each edge must therefore have vector $(\pm1,0)$ or
$(0,\pm1)$. We round both coordinates of each representative down. The
integer coordinate stays fixed, and the other coordinate rounds to one
of the two endpoint coordinates, giving a feasible endpoint selection.
Since $\lfloor x+k\rfloor=\lfloor x\rfloor+k$ for integer $k$, rounding
preserves every edge vector of this tree. Its endpoint cost is still $n-1$.
Conversely, any endpoint tree of cost $n-1$ is feasible in the continuous
problem and attains the same lower bound. Thus the two versions have the
same yes-instances, and the endpoint certificate in Theorem~\ref{thm:npcomplete} works for both.
\end{proof}

\section{Discrete version: EMST-L-D} \label{sec:eptas}

\paragraph*{Overview of the algorithm.}
An EMST on a feasible selection may contain arbitrarily long edges even when all input
segments have unit length. We cap each edge length $d$ at
$\min\{d,R\}$, where $R>2$. Since capping preserves the
nondecreasing order of edge lengths, Kruskal's algorithm~\cite{Kruskal1956} ensures that every EMST remains optimal
under the capped weights. Let $F_R(P)$ denote the capped EMST
cost and $H_R(P)=F(P)-F_R(P)$ be the excess. Inspired by the characterization of MST weight using component
counts in threshold graphs by Chazelle, Rubinfeld, and
Trevisan~\cite{ChazelleRubinfeldTrevisan}, we show that for
any two feasible selections $P,Q$ for EMST-L-D, the $i$-th
smallest edge lengths in their respective EMSTs differ by
at most two, for every $1\leq i\leq n-1$
(Lemma~\ref{lem:2}).
This allows us to bound the change in excess between selections
(Lemma~\ref{lem:tail}). We use the shifting technique of
Hochbaum and Maass~\cite{HochbaumMaass1985} to partition the
plane into square cells of integer side length $h$
(Figure~\ref{fig:shift}) by using grid lines. We fix a prescribed endpoint of
each segment cut by a grid line, retain capped weights within
cells, and assign weight $R$ to edges going across cells (inter-cell edges).
Since the cost of joining the local MSTs is independent of
the endpoint choices, we optimize each cell separately by
enumerating all allowed selections of its at most $h^2$
segments. Following Arora~\cite{arora1998polynomial}, we
analyze a uniformly random grid shift and upper-bound the
expected increase in the cost of the EMST with capped weights due to fixing endpoints
and assigning weight $R$ to inter-cell edges. For suitably chosen $R=\Theta(\varepsilon^{-1})$ and
$h=\Theta(\varepsilon^{-2})$, this expected increase is at
most an $O(\varepsilon)$ fraction of the original optimum.
We derandomize by trying all $h^2$ shifts and choosing the
one with minimum rounded modified cost. Together with the
bounds on the change in excess and the rounding error, this
gives a deterministic $(1+\varepsilon)$-approximation for
EMST-L-D using $2^{O(\varepsilon^{-4})}n\log n$ arithmetic
operations for $n\geq2$.

\subsection{EMST-L-D}

For $n=1$ we return either endpoint. We assume $n\geq2$ below, so $F(P)\geq n-1$.
\paragraph*{Capping long edges.}
Let $c_R(d)=\min\{d,R\}$, and let $F_R(P)$ be the MST cost on $P$
with these weights. By Kruskal's
algorithm~\cite{Kruskal1956}, capping does not change the order of edges below $R$; all longer edges are tied at $R$. 
By Lemma~\ref{lem:1}, every EMST has the same sorted lengths, so each remains
optimal after capping and $H_R(P)=\sum_i\max\{0,\lambda_i(P)-R\}$.
\begin{lemma}\label{lem:tail}
For any two feasible selections of endpoints generating $P$ and $Q$,
\[
 H_R(Q)-\frac{2F(Q)}R\leq H_R(P)
 \leq H_R(Q)+\frac{2F(Q)}{R-2}.
\]
\end{lemma}
\begin{proof}
Since the ordered lengths change by at most $2$ (i.e., $|\lambda_i(P) - \lambda_i(Q)| \le 2$), the value of the excess increases by at most $2$. 
An excess can increase only if $\lambda_i(Q)>R-2$ and decrease only if $\lambda_i(Q)>R$.
Since the lengths sum to $F(Q)$, at most $F(Q)/(R-2)$ terms can increase and $F(Q)/R$ can decrease.
\end{proof}

\begin{figure}[tbp]
\centering
\includegraphics[width=.75\linewidth]{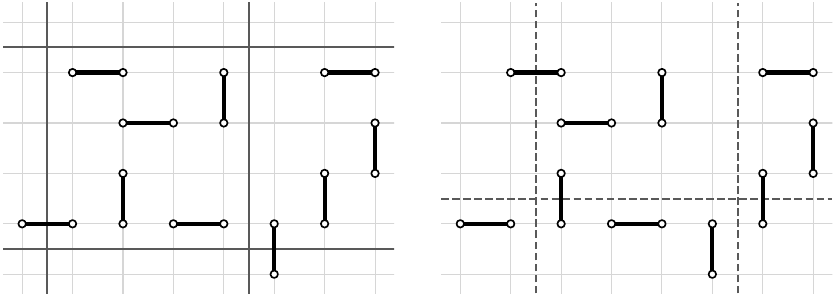}
\caption{Two shifts of the square grid.}
\label{fig:shift}
\end{figure}

\paragraph*{Shifting the grid.}
For each segment, we take its left endpoint if it is horizontal and its lower
endpoint if it is vertical. We call this its prescribed endpoint $\bar p_i$.
For an integer $h\geq2$ and shift $z=(\alpha,\beta)\in\{0,\ldots,h-1\}^2$,
we draw grid lines $x=\alpha+1/2+sh$ and $y=\beta+1/2+th$, for $s,t\in\mathbb Z$
(Figure~\ref{fig:shift}). Each cell includes its left and bottom sides and excludes its top and right sides.

We assign segment $i$ to the cell containing $\bar p_i$. If a grid line cuts the
segment, we choose $\bar p_i$. Otherwise, segment $i$  is completely contained in some cell. A cell has
$h^2$ lattice points, and the prescribed endpoints are distinct, so we assign at
most $h^2$ segments to it. Let $\mathcal C_z$ be the set of cells to which at least
one segment is assigned, and let $k_z=|\mathcal C_z|$.
We call an endpoint selection $P$ allowed for shift $z$
if it chooses the prescribed endpoint of every cut segment.
For such a selection, we assign weight $\min\{d,R\}$ to
an edge of length $d$ within a cell and weight $R$ to
every edge whose endpoints lie in different cells. Let $F_R(P\cap C)$ be the capped MST cost of the points of $P$ in a cell $C\in\mathcal C_z$.
The resulting MST has cost
\begin{equation}\label{eq:cell-cost}
 G_z(P)=\sum_{C\in\mathcal C_z}F_R(P\cap C)+R(k_z-1)\geq F_R(P).
\end{equation}
The equality follows from Kruskal's algorithm by processing
edges of weight $R$ within cells before edges of the same
weight between cells.
Kruskal's algorithm then joins the $k_z$ cell trees with $k_z-1$ edges of weight
$R$. The inequality holds because we only increase edge weights.

\begin{figure}[tbp]
    \centering
    \includegraphics[width=0.5\linewidth]{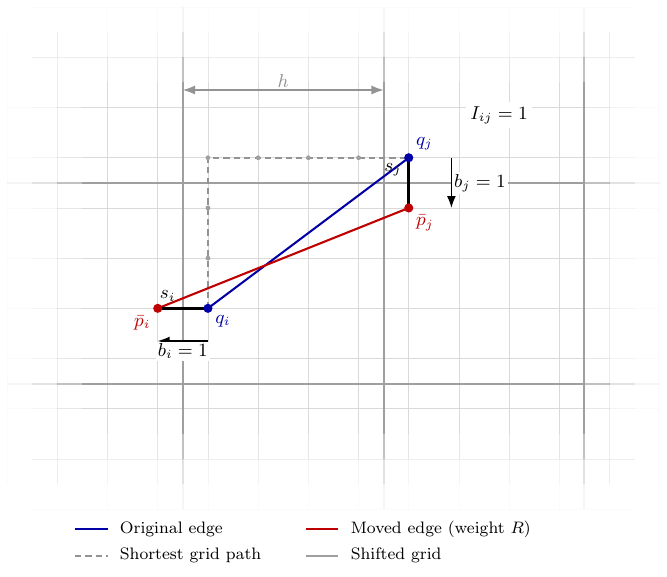}
    \caption{Moving endpoints of cut segments and the
    shortest grid path between $q_i$ and $q_j$.}
    \label{fig:edge-increase}
\end{figure}
To show that the grid partition loses little cost, we average the weight increase of a fixed EMST over all $h^2$ grid shifts.

\begin{lemma}\label{lem:shift-min}
For every selection $Q$, some shift $z$ allows a selection $Q^z$ with
$G_z(Q^z)\leq F_R(Q)+4(R+1)F(Q)/h$.
\end{lemma}
\begin{proof}
We start with an EMST on $Q$ and choose a shift uniformly at random. For a segment which is cut by the grid lines during the shift, we move the representative to its prescribed endpoint. This gives
a selection $Q^z$ on which we keep the same tree edges. Exactly $h$ of the $h^2$ grid shifts cut a given unit grid segment, so
each such segment is cut with probability $1/h$. If lattice points
$u$ and $v$ lie in different cells, the grid must cut at least one of
the $\|u-v\|_1$ unit steps on a shortest grid path from $u$ to $v$.
By the union bound, the probability that $u$ and $v$ lie in different
cells is at most $\|u-v\|_1/h$. We apply this bound to the endpoints
of an edge $q_iq_j$ of the EMST on $Q$, as illustrated in
Figure~\ref{fig:edge-increase}. Let $b_i$ be $1$ if the grid cuts segment $i$ and $0$ otherwise, and define $b_j$ in the
same way. Let $I_{ij}$ be $1$ if $q_i$ and $q_j$ lie in different
cells before we move them, and $0$ otherwise.

Moving the endpoints increases the capped edge length by at most
$b_i+b_j$, since we move a point only if its segment is cut, and then
by at most one unit. If the endpoints lie in different cells after
the move, we give the edge a weight of $R$, which adds at most $R$ more.
This can happen only if the endpoints were already in different cells
or at least one of their segments was cut. Thus the increase on this
edge is at most
\[
 (b_i+b_j)+R(I_{ij}+b_i+b_j)=(R+1)(b_i+b_j)+RI_{ij}.
\]

Each unit segment is cut with probability $1/h$, so
$\mathbb E[b_i]=\mathbb E[b_j]=1/h$. A shortest grid path from $q_i$
to $q_j$ has $\|q_i-q_j\|_1$ unit steps. If $I_{ij}=1$, the grid must
cut at least one of these steps. Each step is cut with probability
$1/h$, so the union bound gives $\mathbb E[I_{ij}]\leq\|q_i-q_j\|_1/h$.
Taking expectations, we bound the increase on this edge by
\[
 (R+1)\bigl(\mathbb E[b_i]+\mathbb E[b_j]\bigr)+R\mathbb E[I_{ij}]
 \leq \frac{2(R+1)+R\|q_i-q_j\|_1}{h}.
\]

The tree has $n-1$ edges of total Euclidean length $F(Q)$. Summing
over its edges and using $\|v\|_1\leq\sqrt{2}\|v\|_2$, we bound the
expected total increase by
\[
 \frac{2(R+1)(n-1)+\sqrt{2}R F(Q)}{h}
 \leq \frac{4(R+1)F(Q)}{h},
\]
since $F(Q)\geq n-1$. For at least one shift $z$, the increase is at
most this bound. The tree has capped cost $F_R(Q)$ before the move
and still spans $Q^z$ afterward. Since $G_z(Q^z)$ is the minimum
spanning tree cost under the new weights, we obtain
$G_z(Q^z)\leq F_R(Q)+4(R+1)F(Q)/h$.
\end{proof}

We choose $R=2+\lceil8/\varepsilon\rceil$,
$h=\lceil16(R+1)/\varepsilon\rceil$, and $\tau=\varepsilon/4$.
To compare costs using rational numbers, we round each edge length $d$
up to the nearest multiple of $\tau$ and then cap it at $R$. The resulting
weight is $\widehat c(d)=\min\{R,\tau\lceil d/\tau\rceil\}$. We write
$\widehat F_R$ for the MST cost with these weights and break ties in a
fixed order.

\begin{algorithm}[t]
\caption{Minimum endpoint MST}\label{alg:endpoint-mst}
\KwIn{A family $\mathcal L$ of $n$ pairwise-disjoint
unit grid segments and rational $0<\varepsilon\le 1$.}
\If{$n=1$}{
  \Return either endpoint and its one-vertex tree\;
}
Choose the prescribed endpoint $\bar p_i$ of each segment as above\;
\ForEach{of the $h^2$ shifts $z$}{
  Assign each segment to the cell containing $\bar p_i$.
  If the grid cuts the segment, choose $\bar p_i$\;
  Let $k_z$ be the number of occupied cells\;
  \ForEach{occupied cell $C$}{
    Try all allowed endpoint selections in $C$ and keep a selection
    $P_{z,C}$ with the smallest rounded MST cost $\widehat F_R(P_{z,C})$\;
  }
  Set $P_z=\bigcup_C P_{z,C}$ and
  $\Phi_z=\sum_C\widehat F_R(P_{z,C})+R(k_z-1)$\;
}
Choose a shift $z$ with the smallest score $\Phi_z$\;
\Return $P_z$ and its Euclidean MST\;
\end{algorithm}

\begin{theorem}\label{thm:min}
Let $\mathcal L$ be a family of $n$ pairwise disjoint unit grid segments,
and let $0<\varepsilon\leq1$ be rational. Algorithm~\ref{alg:endpoint-mst}
returns an endpoint selection $P_{\mathrm{out}}$ satisfying
$F(P_{\mathrm{out}})\leq(1+\varepsilon)\OPT_{\mathrm{end}}$.
The algorithm is deterministic and uses
$2^{O(\varepsilon^{-4})}n\log n$ arithmetic operations for $n\geq2$.
\end{theorem}

\begin{proof}
For $n=1$, we return either endpoint. Assume $n\geq2$. Let $z$ be a
shift, and let $X$ be any selection allowed for this shift. A cell with
$s$ selected points has $s-1$ edges in its local MST. Summing over the
$k_z$ occupied cells, we get $n-k_z$ edges. Rounding adds at most
$\tau$ per edge, and joining the cells still costs $R(k_z-1)$.
Thus the rounded score of $X$ is at most $G_z(X)+(n-k_z)\tau$.

In each cell we try every allowed selection, including the one used
by $X$, and keep one with the smallest rounded cost. Our selection
$P_z$ therefore has score $\Phi_z\leq G_z(X)+(n-k_z)\tau$.
Since rounding and charging $R$ between cells can only increase edge
weights, \eqref{eq:cell-cost} gives
\[
 F_R(P_z)\leq\Phi_z\leq G_z(X)+(n-k_z)\tau.
\]

Let $Q$ be an optimal endpoint selection. By Lemma~\ref{lem:shift-min},
some shift $z$ allows a selection $Q^z$ with
$G_z(Q^z)\leq F_R(Q)+4(R+1)F(Q)/h$. We use $X=Q^z$ in the bound
above. Let $\hat z$ be the shift chosen by the algorithm. Since we try
every shift, $\Phi_{\hat z}\leq\Phi_z$. Hence
\[
 F_R(P_{\mathrm{out}})\leq\Phi_{\hat z}\leq\Phi_z
 \leq F_R(Q)+\frac{4(R+1)}{h}F(Q)+(n-k_z)\tau.
\]
Here $(n-k_z)\tau\leq\tau F(Q)$ because $n-k_z\leq n-1\leq F(Q)$.

We now add back the cost above $R$. By Lemma~\ref{lem:tail},
$H_R(P_{\mathrm{out}})\leq H_R(Q)+2F(Q)/(R-2)$. Since
$F(P)=F_R(P)+H_R(P)$ for every selection $P$, we get
\[
 F(P_{\mathrm{out}})\leq
 \left(1+\frac{4(R+1)}{h}+\tau+\frac{2}{R-2}\right)F(Q).
\]
Our choices of $h$, $\tau$ and $R$ make each error term at most
$\varepsilon/4$. Their sum is at most $\varepsilon$, and
$F(Q)=\OPT_{\mathrm{end}}$. This proves the guarantee.

For each shift, we sort the cell indices in $O(n\log n)$ operations,
counting floor division as one operation. Each occupied cell contains
at most $h^2$ segments, so we try at most $2^{h^2}$ selections.
For each selection, we round the edge weights and compute a local MST.
Since $d^2$, $R$ and $\tau$ are rational, all comparisons can
be performed exactly using rational arithmetic.
For an edge of length $d$, if $d^2\geq R^2$, we use weight $R$.
Otherwise, by binary search over integers
$1\leq j\leq\lceil R/\tau\rceil$, we find the least $j$
satisfying $(j\tau)^2\geq d^2$ and use weight
$\min\{R,j\tau\}$.
 These comparisons use rational numbers, and the
work per selection is polynomial in $h$. We try $h^2$ shifts and
visit at most $n$ occupied cells per shift. Since
$h=O(\varepsilon^{-2})$, the total is
$2^{O(\varepsilon^{-4})}n\log n$ arithmetic operations, including
the final EMST on $P_{\mathrm{out}}$.
\end{proof}

\section{Continuous version: EMST-L-C}
\label{sec:cont-version}
Recall the definitions of EMST-L-C and EMST-L-D.
Fix a tree topology $T$ on the vertex set $[n]$, where
vertex $i$ represents segment $l_i$. For a feasible
selection $P$, define
\[
 L_T(P)=\sum_{\{i,j\}\in E(T)}\|p_i-p_j\|_2,
 \qquad
 C_T=\min_{p_i\in l_i}L_T(P),
 \qquad
 E_T=\min_{p_i\in\{a_i,b_i\}}L_T(P).
\]
Thus, $C_T$ and $E_T$ are the minimum costs for EMST-L-C
and EMST-L-D, respectively, when the tree topology $T$
is fixed. Since $F(P)=\min_T L_T(P)$, we have
\[
 \OPT_{\mathrm{cont}}=\min_T C_T
 \qquad\text{and}\qquad
 \OPT_{\mathrm{end}}=\min_T E_T.
\]

\subsection{EMST-L-C}
We round all representatives using a common random shift that preserves the expected Manhattan length of each edge. This shows that the optimal endpoint selection costs at most \(\sqrt{2}\) times the continuous optimum. Consequently, the EPTAS for EMST-L-D yields a deterministic \((\sqrt{2}+\varepsilon)\)-approximation for EMST-L-C.
\begin{theorem}\label{theorem: Continuous}
For every fixed tree topology $T$, $C_T\leq E_T\leq\sqrt{2}C_T.$
Consequently, a $(1+\eta)$-approximation for EMST-L-D gives a $\sqrt{2}(1+\eta)$-approximation for EMST-L-C. In particular, our EPTAS for EMST-L-D gives a deterministic
$(\sqrt{2}+\varepsilon)$-approximation for EMST-L-C while selecting only endpoints.
\end{theorem}

\begin{proof}
Since every feasible selection for EMST-L-D is also
feasible for EMST-L-C, we have $C_T\leq E_T$.
For the upper bound, choose $U$ uniformly at random from
$[0,1)$ and define $r_U(x)=\lfloor x+U\rfloor,\quad R_U(x,y)=(r_U(x),r_U(y)).$

We use the same $U$ for both coordinates of every point.
For $x=k+t$, where $k\in\mathbb Z$ and $0\leq t<1$,
$r_U(x)$ equals $k+1$ with probability $t$ and $k$ with
probability $1-t$. Hence, $\mathbb E[r_U(x)]=x$.
Moreover, $r_U$ is nondecreasing for every $U$.
Thus, for $x\geq y$, $\mathbb E[|r_U(x)-r_U(y)|]
 =\mathbb E[r_U(x)-r_U(y)]=x-y.$
By symmetry, for any $x,y\in\mathbb R$,
\begin{equation}\label{eq:rounding}
 \mathbb E[|r_U(x)-r_U(y)|]=|x-y|.
\end{equation}
Let $P=(p_1,\ldots,p_n)$ be a feasible selection for
EMST-L-C and put
$Q_U=(R_U(p_1),\ldots,R_U(p_n))$.
Since each $l_i$ is a horizontal or vertical unit segment
with integer endpoints, rounding leaves one coordinate
of $p_i$ unchanged and rounds the other to an endpoint
coordinate. Thus, $R_U(p_i)\in\{a_i,b_i\}$, and $Q_U$
is a feasible selection for EMST-L-D.
Applying~\eqref{eq:rounding} to both coordinates gives
\begin{equation}\label{eq:l1round}
 \mathbb E[\|R_U(p_i)-R_U(p_j)\|_1]
 =\|p_i-p_j\|_1.
\end{equation}
Using $\|v\|_2\leq\|v\|_1\leq\sqrt{2}\|v\|_2$ and
summing over the edges of $T$, we obtain
\[
\begin{aligned}
 \mathbb E[L_T(Q_U)]
 &\leq\sum_{\{i,j\}\in E(T)}
       \mathbb E[\|R_U(p_i)-R_U(p_j)\|_1]\\
 &=\sum_{\{i,j\}\in E(T)}\|p_i-p_j\|_1\\
 &\leq\sqrt{2}L_T(P).
\end{aligned}
\]
Hence, there exists a shift $U$ such that
\begin{equation}\label{eq:shift}
 L_T(Q_U)\leq\sqrt{2}L_T(P).
\end{equation}
Taking $P$ to attain $C_T$ gives
$E_T\leq\sqrt{2}C_T$. Minimizing over all tree topologies,
we obtain
\[
 \OPT_{\mathrm{cont}}
 \leq\OPT_{\mathrm{end}}
 \leq\sqrt{2}\OPT_{\mathrm{cont}}.
\]
Thus, if an algorithm returns a feasible selection $P$
for EMST-L-D with approximation factor $1+\eta$, then
\[
 F(P)\leq(1+\eta)\OPT_{\mathrm{end}}
 \leq\sqrt{2}(1+\eta)\OPT_{\mathrm{cont}}.
\]
Hence, the same selection gives a $\sqrt{2}(1+\eta)$-approximation
for EMST-L-C.
For rational $0<\varepsilon\leq1$, taking
$\eta=\varepsilon/2$ in Theorem~\ref{thm:min} gives
the desired $(\sqrt{2}+\varepsilon)$-approximation
for EMST-L-C.
\end{proof}

\begin{theorem}\label{thm:l1-eptas}
Under the Manhattan metric, the optimal costs of
the discrete and continuous versions are equal, that is, $\OPT_{\mathrm{end},1}=\OPT_{\mathrm{cont},1}$.
For rational $0<\varepsilon\leq1$, a deterministic algorithm
returns an endpoint selection $P$ satisfying $F_1(P)\leq(1+\varepsilon)\OPT_{\mathrm{cont},1}$.
The algorithm uses $2^{O(\varepsilon^{-4})}n\log n$
arithmetic operations for $n\geq2$.
\end{theorem}

Under the Manhattan metric, there exists an optimal
continuous selection consisting only of segment endpoints,
so $\OPT_{\mathrm{end},1}=\OPT_{\mathrm{cont},1}$.
This follows from the common-shift rounding argument
in Theorem~\ref{theorem: Continuous}, without the $\sqrt{2}$
factor arising from the comparison of the $L_1$ and
$L_2$ norms. Consequently, running
Algorithm~\ref{alg:endpoint-mst} using Manhattan distances
throughout yields a deterministic $(1+\varepsilon)$-approximation
for both versions in the same running time.

\begin{proof}
Let $P^*=(p_1^*,\ldots,p_n^*)$ be an optimal selection
for the continuous problem under the Manhattan metric,
and let $T$ be the topology of a Manhattan MST on $P^*$.
Put $Q_U=(R_U(p_1^*),\ldots,R_U(p_n^*))$.
By~\eqref{eq:l1round}, the common-shift rounding
preserves the expected Manhattan length of each edge
of $T$. Hence,
\[
\mathbb E[F_1(Q_U)]
\leq \sum_{\{i,j\}\in E(T)}
\mathbb E[\|R_U(p_i^*)-R_U(p_j^*)\|_1]
=\OPT_{\mathrm{cont},1}.
\]
Thus, there exists a shift $U$ for which
$F_1(Q_U)\leq\OPT_{\mathrm{cont},1}$.
Since $Q_U$ is a feasible endpoint selection, we have
$\OPT_{\mathrm{end},1}\leq\OPT_{\mathrm{cont},1}$.
The reverse inequality follows because every feasible
selection for the discrete problem is also feasible
for the continuous problem.
Therefore, $\OPT_{\mathrm{end},1}=\OPT_{\mathrm{cont},1}$.

We run Algorithm~\ref{alg:endpoint-mst} using Manhattan
distances throughout. Changing the selected endpoint
of a segment still moves its representative by at most
one unit under the Manhattan metric.
Hence, the proofs of Lemmas~\ref{lem:2} and~\ref{lem:tail}
remain valid. The endpoints of an edge of Manhattan
length $d$ lie in different cells with probability
at most $d/h$ under a uniformly random grid shift.
Following the same shifting argument as in the
Euclidean case, for any endpoint selection $Q$,
the expected increase in the capped MST cost is at most
\[
\frac{2(R+1)(n-1)+RF_1(Q)}{h}
\leq \frac{4(R+1)F_1(Q)}{h},
\]
since $F_1(Q)\geq n-1$.
The cell decomposition, rounding error and running-time
analysis follow as in Theorem~\ref{thm:min}.
The final Manhattan MST can be computed in
$O(n\log n)$ time~\cite{GuibasStolfi1983}.
Thus, we obtain a deterministic
$(1+\varepsilon)$-approximation for the discrete problem
under the Manhattan metric, and hence for the continuous
problem, by the equality of their optimal costs.
\end{proof}

\section{Conclusion and future directions}We study the problem of choosing one point per unit grid segment to minimize the resulting MST weight.
An open question is whether a PTAS exists even for disjoint horizontal unit segments with arbitrary real coordinates, placed arbitrarily close together.

\section*{Acknowledgements} We thank Arijit Ghosh and Pritam Majumdar for helpful discussions.

\bibliographystyle{plainurl}
\bibliography{references}

\section*{AI Statement}
The authors formulated the threshold problem and supplied the rectilinear monotone planar 3-SAT embedding and the reference~\cite{DisserEtAl2014} by Disser, Mihal{\'a}k, Montanari, and Widmayer.
ChatGPT (GPT-6 Astra) developed the gadget formulas and the correctness proof. The authors revised and checked the construction, reducing the worked example from several thousand segments to several hundred.
The model also assisted with exposition. The authors verified all mathematical claims and take full responsibility for the paper.

\end{document}